# Probing phase robustness and size effect in 2D nanosized copper chalcogenides via *in situ* tracking

Urvi Parekh[1], Liubomyr Matviishyn[1], Henrik Lund[2], Kevin Oldenburg[3], Tobias Korn[1], Christian Klinke[1,3], Rostyslav Lesyuk[1,4,*]

[1] Institute of Physics, University of Rostock, Albert-Einstein-Straße 23, 18059 Rostock, Germany

[2] Leibniz-Institut für Katalyse e.V. an der Universität Rostock, Albert-Einstein-Straße 29a, 18059 Rostock, Germany

[3] Department “Life, Light & Matter”, University of Rostock, Albert-Einstein-Straße 25, 18059 Rostock, Germany

[4] Pidstryhach Institute for applied problems of mechanics and mathematics of NAS of Ukraine, Naukowa str. 3b, 79060 Lviv, Ukraine

*corresponding author: rostyslav.lesyuk@uni-rostock.de

## Abstract

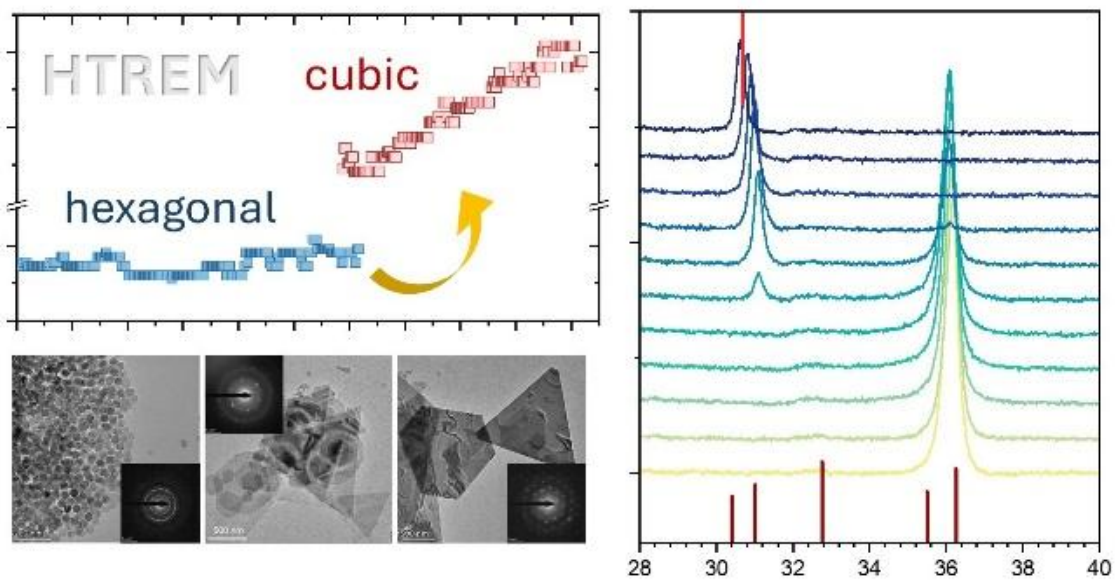

Copper chalcogenides are vacancy-rich semiconductors whose thermal behavior is governed by copper-ion mobility and vacancy ordering. However, it is still challenging to separate nanoscale phase transformation mechanisms from kinetic and geometric effects. Here, we investigate the thermal phase evolution of colloidal, stoichiometric two-dimensional CuS and CuSe nanostructures of different lateral sizes. We follow the transformation by high-resolution, real-space *in-situ* transmission electron microscopy and X-ray diffraction, complemented by *ex situ* Raman and UV–Vis–NIR spectroscopy. The transformation proceeds in two decoupled steps, in which first the chalcogen dimers break and the layers restack into a cubic phase, followed by continued chalcogen loss. The stability of CuS depends on size, with nanoplatelets transforming between 160 and 300 °C, whereas nanosheets remain stable up to 200 °C. CuSe nanosheets show a similar stability, transforming after 240 °C, and both systems convert to a cubic copper-rich phase. Raman spectroscopy confirms that the S–S and Se–Se dimer modes disappear irreversibly. Together, these results show that thermal robustness in 2D copper chalcogenides can be tuned by lateral size, while the anion sets the temperature range over which the transformation proceeds once it begins. These findings can be applied to other 2D nanomaterials that are prone to stoichiometry changes and phase transformations upon heating.

# Introduction

Copper chalcogenides are a versatile family of earth-abundant, defect-tolerant semiconductors whose properties depend strongly on composition, crystal symmetry and defect chemistry. In both copper sulfide (Cu–S) and copper selenide (Cu–Se), small changes in copper content and vacancy arrangement can strongly modulate carrier density[1,2], plasmonic/optical response[3–5], and transport properties[6], making these materials attractive for photothermal conversion, optoelectronics, catalysis, and energy-related applications.[7–9] Understanding their structural transformations is thus critical for the rational design and reliable operation of practical devices such as light absorbers and energy converters, which are processed or operated at elevated temperatures. Both systems have several polymorphs separated by small energy differences and connected by rearrangement of the copper sublattice. Thermal processing can therefore pass through a series of transient states rather than a single symmetry shift.[10,11]

In the Cu–S system, covellite CuS is structurally distinctive because its layered lattice is stabilized by persulfide S-S bonds. These dimers add an additional bonding constraint to the anion framework.[12,13] Klockmannite CuSe is isostructural with covellite. It is built from the same $CuE_3$ (E = S, Se) trigonal-planar and $CuE_4$ tetrahedral layers, with Se–Se dimers in place of the S–S dimers. Substituting the anion therefore changes the strength of the bond that must be broken while leaving the framework intact.[14–16] Upon heating, Cu vacancies redistribute within this framework, which can generate transient vacancy-ordered intermediates (djurleite-/digenite-like) and reduction of the S–S bond is a key factor that directs the transformation pathway.[17–19]

Layered CuS and CuSe are of particular interest for photonics. Unlike $Cu_{2-x}S$ and $Cu_{2-x}Se$, which become plasmonic only through copper vacancies, they are metallic in their stoichiometric form.[4,5,20] Their holes move freely within the layers but hardly along the stacking axis, so in the NIR the in-plane permittivity is negative and the out-of-plane permittivity positive. Such hyperbolic dispersion confines light below the diffraction limit and is usually engineered in metamaterials.[21] Natural hyperbolic crystals mostly work in the mid-infrared,[22,23] with $MoOCl_2$ a recent exception in the visible.[24] For covellite, hyperbolic dispersion between 670 and 1050 nm was predicted from its anisotropic band structure,[25] and it has recently been confirmed experimentally in bulk crystals and nanocrystals of layered copper chalcogenides.[26] It requires the hexagonal quasi-2D lattice, which heating converts into an isotropic cubic phase, so the thermal stability of this lattice sets the limit for their use as hyperbolic media.

In nanostructured systems, the onset temperature also depends on size, since the balance between bulk free energy and surface energy shifts with the surface-to-volume ratio.[27–29] In 2D morphologies such as platelets and sheets, thickness and lateral dimensions additionally regulate defect density, strain accommodation, and diffusion length scales for migrating Cu ions,[8] so nanostructures of identical composition can transform at markedly different temperatures.[27,30,31] In previous studies, stability and structural pathway have not been systematically dissociated,[30–33] which requires samples that differ in one variable at a time.

A further challenge is that transformation pathways are still often inferred from *ex situ* “before/after” characterization.[34,35] Such measurements can miss intermediate states that exist only over narrow temperature or time windows, evolve rapidly with continued heating, or relax during cooling and sample handling.[36,37] This is particularly problematic for vacancy-rich copper chalcogenides, where phases can change continuously through copper-ion migration and vacancy ordering, and where transient intermediates may be difficult to isolate once the sample is returned to ambient conditions. Real-time structural probes in particular of individual nanocrystals are therefore required to distinguish whether a symmetry change proceeds directly or through a sequence of short-lived intermediate phases, and to compare local and ensemble evolution during heating.[38,39]

Here, we report a thermally induced phase transformations in colloidally synthesized CuS nanoplatelets (NPLs), and micron-sized CuS and CuSe nanosheets (NSs). The two CuS samples differ mainly in lateral size, and the two micron-sized samples differ in the anion. We combine high-resolution, real-space, *in situ* TEM with automated FFT-based analysis of large data sets to track local symmetry evolution. We combine these measurements with *in situ* XRD to follow the phase evolution of the ensemble and complement them by Raman spectroscopy and UV–VIS–NIR absorption to follow the vibrational modes of chalcogen dimers and plasmonic resonances of quasi-free holes. From these data, we derive a unified picture of phase evolution from hexagonal to cubic phase in CuS and CuSe, in which a structural step is followed by continued chalcogen loss providing a mechanistic and design-relevant framework for achieving thermal robustness and phase tunability in these nanostructures. We expect this separation into a structural and a compositional step to apply to other 2D nanomaterials that change stoichiometry during thermal treatment.

# Results and Discussion

## *Morphology and crystallinity of the as-synthesized nanocrystals*

The three structures investigated here represent two distinct sizes and anion chemistries. CuS NPLs display uniform hexagonal disc-like morphology with lateral size of ~50 nm.[4] CuS NSs and CuSe NSs are triangular or hexagonal sheets with lateral sizes of 1 to 4 µm, as characterized by TEM (Figure 1).[4,5] Both CuS samples index to covellite ($P6_3/mmc$, $a$ = 3.794 Å, $c$ = 16.34 Å)[15] and the CuSe sheets to klockmannite ($P6_3/mmc$, $a$ = 3.94 Å, $c$ = 17.25 Å)[14] (Table S1) both having rotational six-fold screw symmetry along the c-axis. The CuS sheets were grown from the platelets by seeded growth, so the two CuS samples share precursor chemistry, ligand shell and crystal structure and differ only in lateral size, while the two nanosheet samples differ only in the anion.

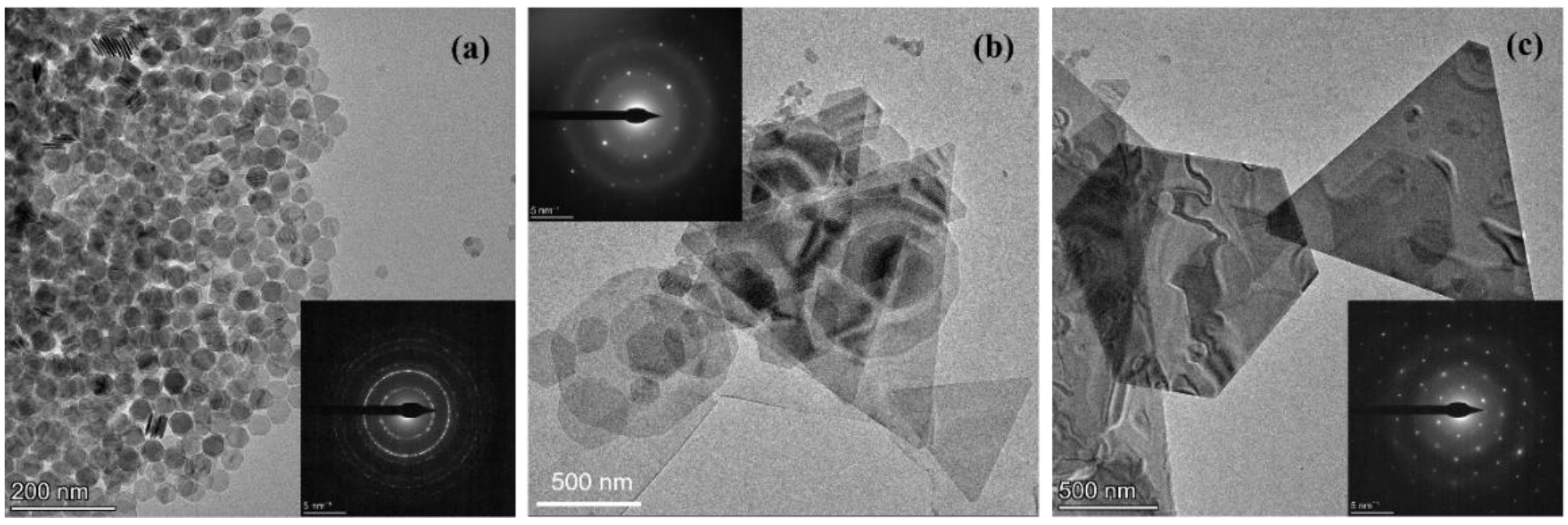

**Figure 1.** Morphology of the starting materials. TEM images of (a) CuS NPLs, (b) CuS NSs and (c) CuSe NSs. Insets show the corresponding SAED patterns, each indexed on the hexagonal [001] zone axis, with the rings of {100}, {110}, {200} and {210} reflections.

### *Single particle in situ TEM*

We first heated single crystals on a MEMS membrane in the TEM and followed their lattice spacings during heating. Images were recorded continuously with each frame Fourier transformed (FFT), and the distance of every reflection from the center of the FFT was tracked (Fig. S1). This gives the in-plane d-spacings at every single degree for all the samples (Figures 2a–c and S3).

At room temperature, all three crystals lie flat with their basal plane normal to the beam and give the hexagonal [001] pattern, with the {100}, {110}, {200} and {210} reflections of covellite and klockmannite. The distances of the reflections from the center of this pattern stand in the ratios $1 : \sqrt{3} : 2 : \sqrt{7}$. For each reflection, we use the number $N = h^2 + hk + k^2$, where $h$ and $k$ are its Miller indices. $N$ is the squared distance of the reflection from the center in units of the {100} distance, so the radial distance itself scales as $\sqrt{N}$.[40] At the start of each heating series, the lattice parameter $a$ is 3.88 Å in the CuS NPL, 3.86 Å in the CuS NS and 3.94 Å in the CuSe NS. During heating, each crystal transforms from the hexagonal into a copper-rich cubic phase. The cubic product also shows the same six-fold pattern along [111], so the FFT pattern appears as reflections disappearing or shifting rather than as a change in the symmetry of the pattern. Only the {110} reflection continues into the product, where it becomes the cubic {220}. We follow this reflection through each series and calculate from it the lattice parameter $a$ of the parent phase and $a_c$ of the cubic product phase (Figure 2a–c).

In the CuS NPL, the parent {110} reflection and the product {220} reflection appear as two separate peaks while the crystal transforms (Figure S2). The parent phase is present from 100 to 223.6 °C with $a = 3.87 \pm 0.012$ Å. The cubic {220} appears at 215 °C with $a_c = 5.65$ Å, and the two phases thus coexist in the same pattern from 215 to 223 °C. At the same temperature, the {200} line jumps to the position of the cubic {311} and gives the same cubic lattice parameter. The {311} reflection belongs to the [112] zone of the cubic product, on which the NPL ends, probably because it tilted (Figures 2g and S3a).

In the CuS NS, all four spacings stay constant up to 253 °C. At 255 °C, a new reflection appears at 5.017 $nm^{-1}$ next to the parent {110} at 5.188 $nm^{-1}$, and its spacing is 3.4% larger. Both the phases coexist until 281 °C, with the parent reflections lost in sequence (Figures 2b and S3b). Only the product reflection descended from {110} remains, which is indexed as the cubic {220} after transformation. It gives $a_c$ = 5.64 Å at 255 °C, rising to 5.73 Å by 298 °C and even further by 400 °C.

In contrast, the CuSe NS reaches the same endpoint within about a quarter of that interval. Its spacings are constant up to 243 °C, after which the {110} and {220} reflections both move closer to the center, showing change in lattice. The product first appears at 245 °C, {100} is last seen at 249 °C and {200} at 251 °C, so the two phases coexist over 6 °C. The two surviving reflections stand in the ratio 2.03, close to the ratio of 2 between the cubic {220} and {440}, and give $a_c$ = 5.72 Å at 255 °C.

Three features are common to the three crystals. First, all three form a cubic product, with a cell of 5.65 and 5.64 Å in the two CuS samples and a larger one, 5.72 Å, in the CuSe NS at first appearance. Second, the d-spacing of the {110} reflection, which becomes the cubic {220}, increases discontinuously at the transformation, by 3.4% in the CuS NS and 2.0% in the CuSe NS. Third, the product continues to expand after the parent phase has gone, with an expansion coefficient an order of magnitude faster than a lattice expands thermally. Fourier transforms recorded after the transformation confirm the product independently of the tracking. The CuS nanosheet gives six reflections at a single radius, 60° apart, which index to the [111] zone with a cell of 5.75 ± 0.03 Å (Figure 2h). The NPL gives a rectangular pattern, which among all fcc zones matches only to [112], with a cell of 5.73 ± 0.06 Å (Figure 2g). The [111] and [112] zones share the {220} reflection and lie 19.5° apart. This suggests that the platelet might have tipped on the membrane by this angle during the transformation, which keeps the tracked {110} → {220} line in view.

### ***In situ XRD: phase evolution across ensemble***

To get structural information complementary to HRTEM, *in situ* X-ray diffraction (XRD) was performed. While TEM offers the highest structural precision level, it misses the out-of-plane transformations in the case of aligned quasi-2D nanosheets. XRD also records reflections with a component along the stacking axis, such as covellite (102), (103) and (006) and the cubic (111), and averages over many crystals. Patterns were recorded from 40 to 400 °C in 20 °C steps. The temperature was held at each step while four scans were averaged. Selected patterns are shown in Figure 3a–c together with the reference patterns of hexagonal covellite and klockmannite and their cubic counterparts digenite $Cu_{1.8}S$[41] and berzelianite $Cu_{1.8}Se$.[42] Reflections of the platinum heater near 47° and 55° are excluded. The onset is the first temperature at which the parent reflections drop below their low-temperature level and keep falling. We used the covellite (006) and (110) and klockmannite (006) phases for this purpose (Figure S4).

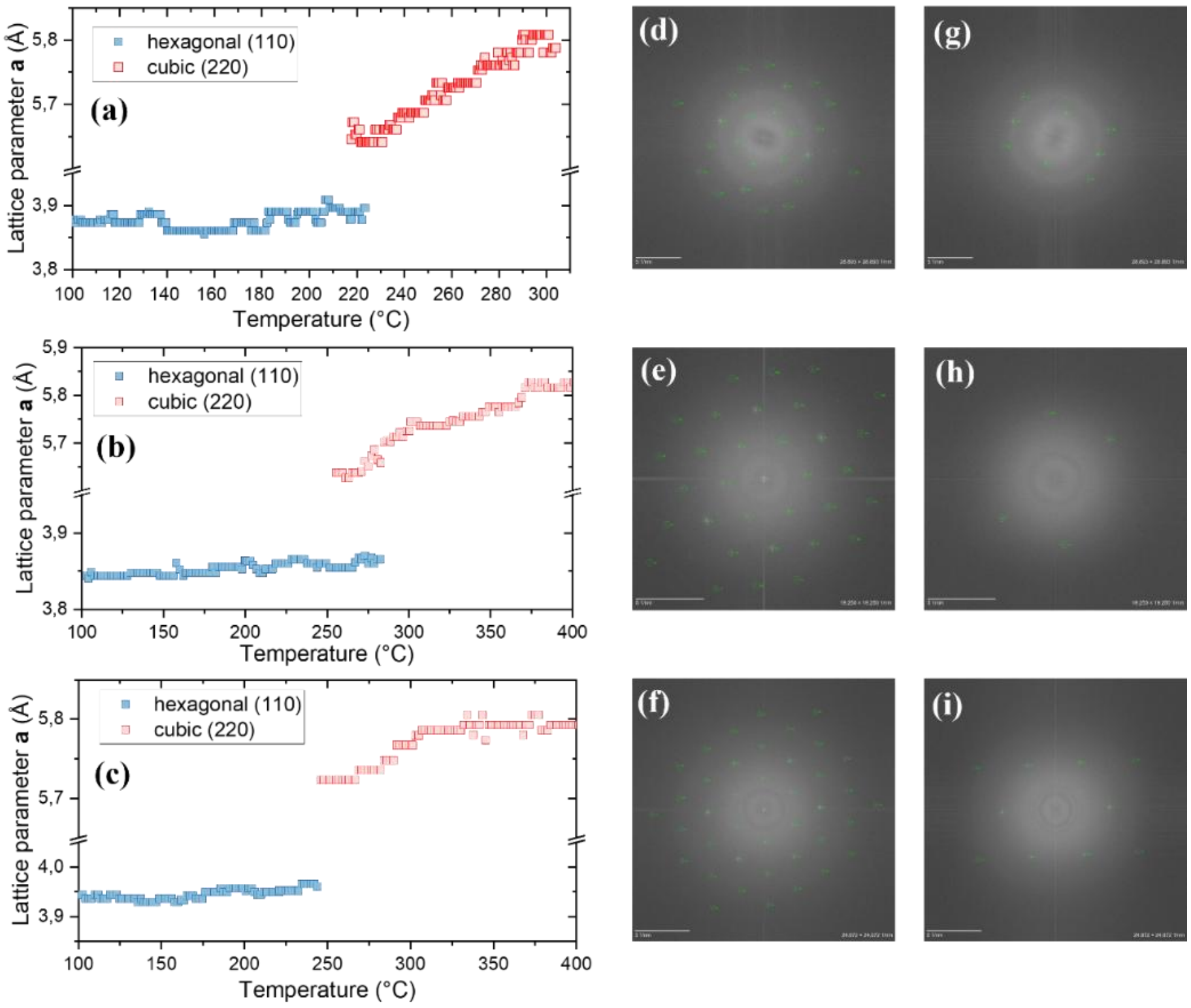

**Figure 2.** *In situ* TEM heating of single crystals. (a-c) Lattice parameters versus temperature for the CuS NPL, CuS NS and CuSe NS, $a$ of the hexagonal parent from the tracked {110} reflection and $a_c$ of the cubic product from the {220} reflection, (d-f) Fourier transforms of the same crystals before heating, each showing the hexagonal [001] pattern. (g-i) Fourier transforms after conversion.

The two CuS samples follow the same phase-transformation route but at different temperatures. The NPLs begin to transform at 160 °C and the NSs at 200 °C. Both form the same cubic product. In the NSs, a reflection at 32.3° ($d = 3.22$ Å) starts to grow at 240 °C, increases more than thirtyfold as the covellite pattern disappears, and persists to 400 °C. It indexes as the (111) reflection of a cubic cell with $a = 5.58$ Å, consistent with digenite.[41] In the NPLs, the covellite (100) and (101) reflections merge into a single reflection at 32.3°, the digenite (111), and the overlapping covellite (103)/(006) reflections turn into digenite (200) at 37.2°. The cubic (220) appears at 54.0° from 240 °C and shifts to lower angle by 400 °C. The covellite (102) and (110) reflections have no digenite counterpart and are gone by 300 °C. In the NSs, the basal covellite (002), (004) and (006) reflections fade out at 320 °C while the digenite (111) grows. Both come from the chalcogen layers lying flat on the substrate, whose spacing grows from 2.72 Å in covellite to 3.22 Å in digenite. The route seen by XRD agrees with the electron diffraction, which also shows covellite turning into a cubic digenite-type phase with no other crystalline phase in between. The cubic cell from XRD is about 1% smaller than that from the TEM, within the calibration uncertainty of the TEM.

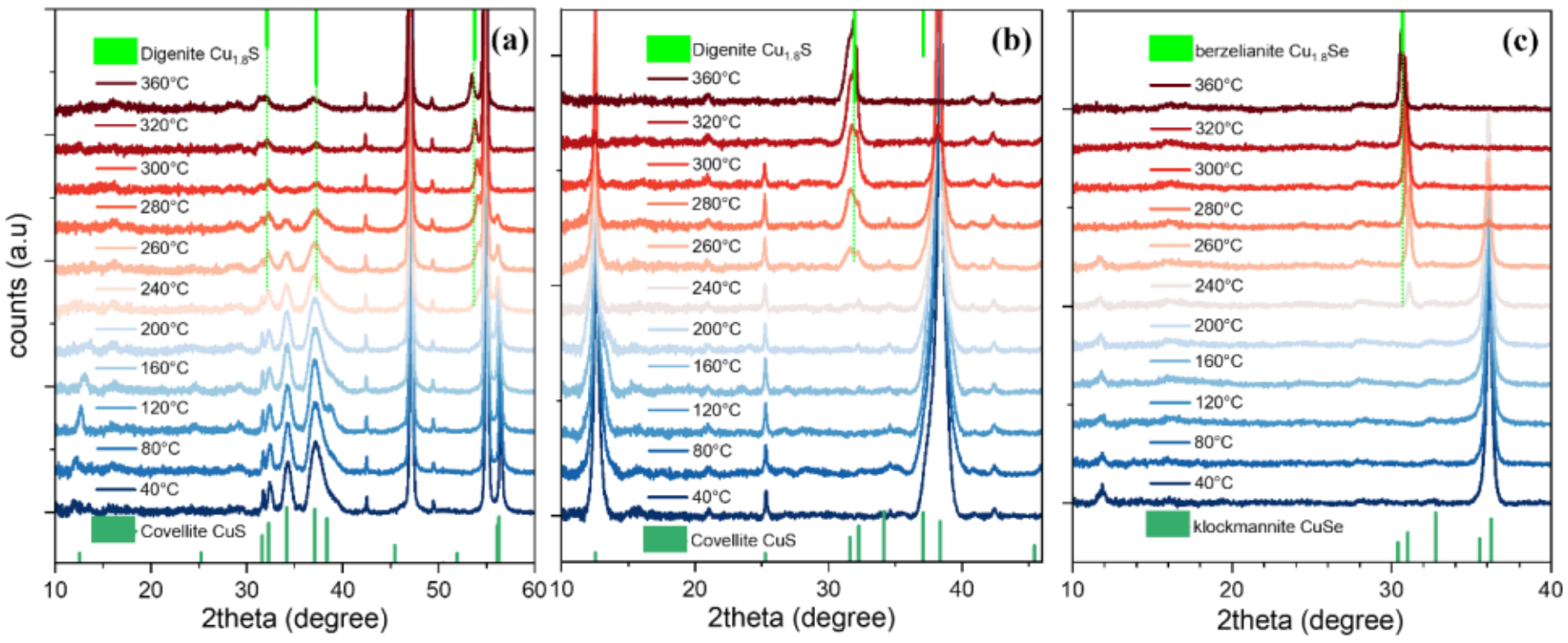

**Figure 3.** *In situ* XRD of the ensembles. (a–c) Patterns of the CuS NPLs, CuS NSs and CuSe NSs recorded from 40 to 400 °C in 20 °C steps (Co Kα). Reflections at 47° and 55° are from the Pt heater.

The CuSe NSs begin to transform at 240 °C, and the klockmannite (006) reflection falls to 2% of its initial intensity by 280 °C. The CuSe NSs thus complete the transformation within 40 °C, whereas the CuS NSs need about 120 °C (200–320 °C). A single reflection appears at 31.1° ($d$ = 3.34 Å) at 240 °C and reaches its maximum at 280 °C, as klockmannite disappears. It indexes as the cubic (111) with $a$ = 5.78 Å, close to berzelianite ($a$ = 5.74 Å). On further heating, it shifts steadily to 30.5° at 400 °C while its width stays the same and its intensity drops to about half. The cubic cell of $Cu_{2-x}Se$ grows as $x$ decreases, so we tentatively attribute this growth to a rising copper content as selenium keeps leaving the crystal.[8,42] Taken together, both anions thus keep evolving after the parent phase has largely disappeared, in each case through the continued shift of a single cubic phase.

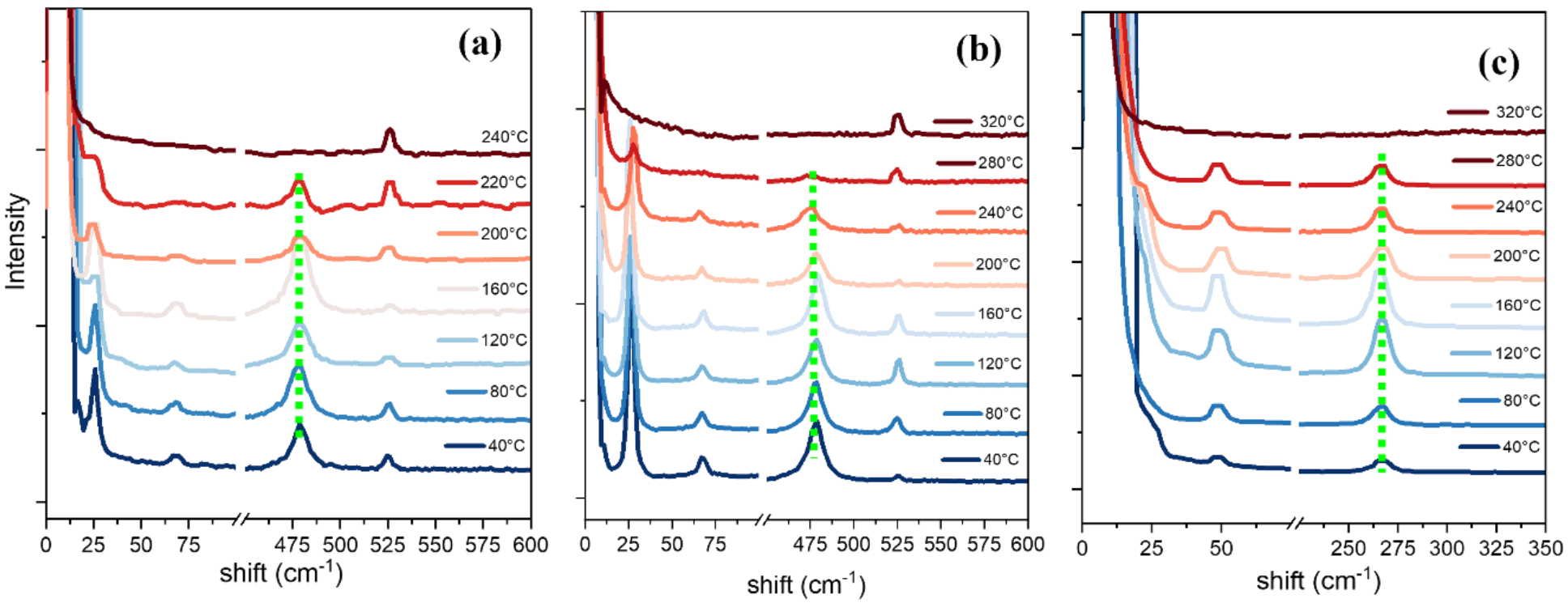

**Figure 4.** Raman spectra after heating to the indicated temperatures, measured *ex situ* at room temperature, for (a) CuS NPLs, (b) CuS NSs and (c) CuSe NSs. The S–S stretch of covellite (476 $cm^{-1}$) and the Se–Se stretch of klockmannite (267 $cm^{-1}$) are marked with green dotted lines; the feature near 520 $cm^{-1}$ is the Si substrate.

### ***Raman Spectroscopy: Vibrational response***

Raman spectroscopy adds structural information that diffraction alone does not give. It is especially useful when phases that lie close in temperature give similar diffraction patterns, as in our case. The chalcogen dimers exist only in the hexagonal parent, so their stretching mode shows how much of the parent bonding remains. Raman spectra were acquired *ex situ*. Each aliquot was heated to its target temperature and cooled before measurement (Figure 4a–c). Covellite exhibits the S–S stretching mode of the persulfide dimer at 476 $cm^{-1}$ and klockmannite the corresponding Se–Se stretch at 267 $cm^{-1}$.[43] A sharp feature near 520 $cm^{-1}$ in the CuS spectra is the first-order line of the silicon substrate and is excluded from the analysis. In every sample, the dimer mode is lost over the same temperature range in which the parent hexagonal phase is lost.

In the CuS NPLs, the S–S stretch persists to 220 °C and is absent at 240 °C. In the CuS NSs, it persists to 280 °C, where it is weak and shifted to 471 $cm^{-1}$, and is absent at 320 °C. In the CuSe NSs, the Se–Se stretch persists to 280 °C and is absent at 320 °C. The low-frequency modes below 100 $cm^{-1}$, which are in-plane shear modes typical of the quasi-2D parent structures, disappear at the same temperatures.[5,44] The dimer mode is therefore last seen 60 °C earlier in the NPLs than in the NSs. This separation is larger than the 40 °C found by *in situ* XRD and the 38 °C found by *in situ* TEM, but all three techniques show the same size effect, although they probe different length scales.

The dimer mode is absent from every spectrum above the temperature of completed transformation, so the product retains no chalcogen dimers. These spectra were measured after cooling, so the dimers do not re-form, and the transformation is irreversible, as observed for bulk samples.[45] Without a reducing agent, a dimer can only break if one of its two atoms leaves the crystal as a neutral atom and the partner keeps both bonding electrons. EDS in the TEM confirms the resulting change in composition. The Cu:S ratio rises from 0.83 before heating to 1.56 after the transformation (Figure S6). We note that EDS of thin crystals on a membrane gives only approximate ratios tending likely to systematically underestimate the copper content, but the rise is clear and corresponding.

### ***Optical response***

Covellite and klockmannite absorb strongly in the NIR through a localized surface plasmon resonance (LSPR). Its quasi-free holes come from the partially filled band formed by hybridized chalcogen $p$ and copper $d$ orbitals, which is intrinsic to both parent structures.[20,46] Tracking this resonance during heating therefore provides an optical probe of the evolving carrier population, complementary to the structural information obtained from diffraction and Raman spectroscopy. The absorption spectra were acquired from the same *ex situ* sample series as the Raman spectra and reflect the carrier concentration retained after cooling (Figure 5).

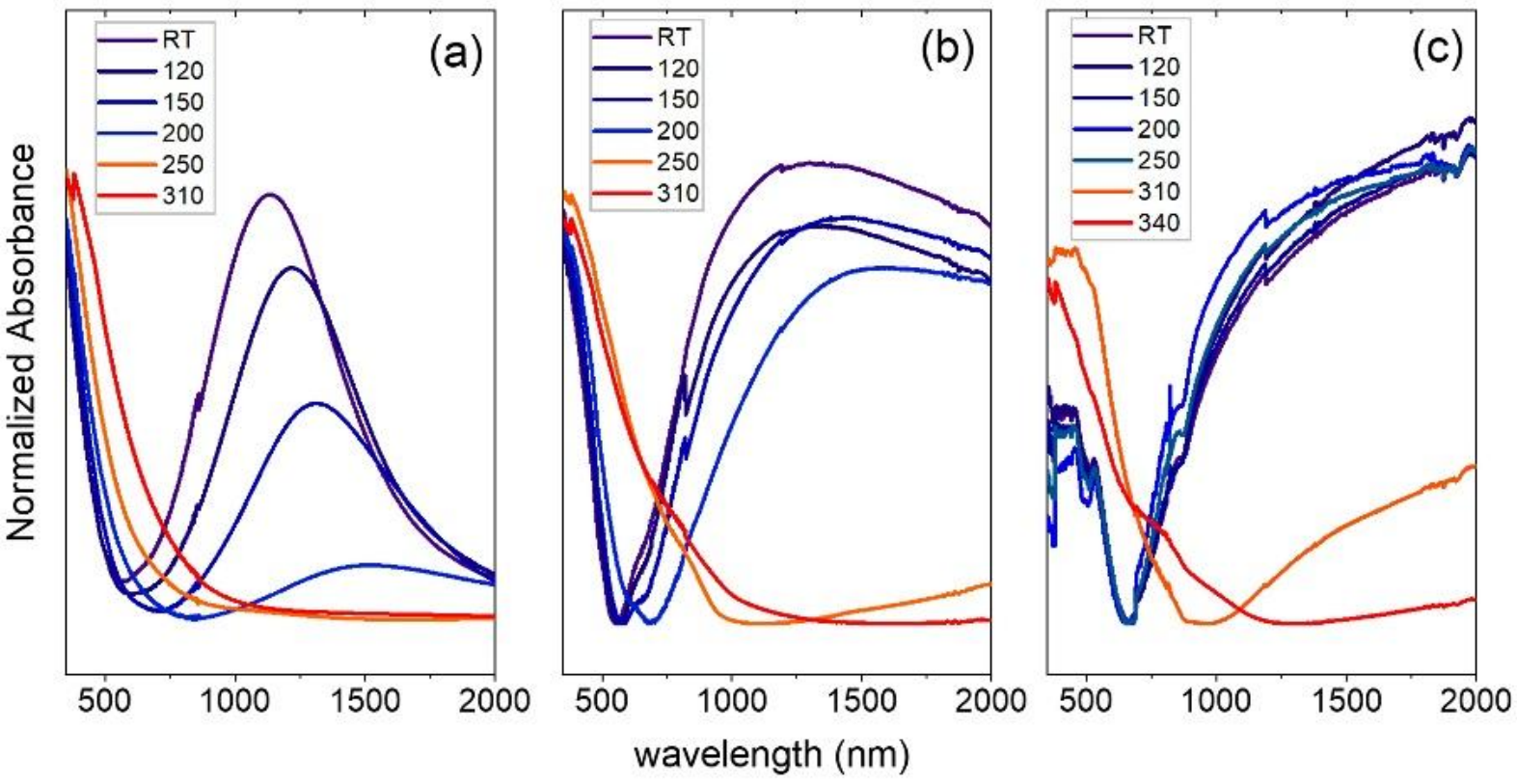

**Figure 5.** UV-vis-NIR absorption spectra after heating to the indicated temperatures, measured *ex situ* at room temperature, for (a) the CuS NPLs, (b) CuS NSs and (c) CuSe NSs, showing the localized surface plasmon resonance of the free holes.

In the CuS NPLs, the resonance weakens and shifts to longer wavelength as heating proceeds, moving from 1130 nm at room temperature to 1315 nm at 150 °C with half its initial intensity. The simultaneous redshift and intensity loss are consistent with a reduction in free-carrier concentration as the parent phase transforms into a more copper-rich phase.[4] The plasmon changes before the structure. At 150 °C, the NPLs are still below the XRD onset of 160 °C, and their S–S mode persists to 220 °C. A small loss of sulfur from the surface may lower the hole density before the lattice changes. The larger NSs retain 70% of their initial NIR absorbance at 200 °C, whereas the smaller crystals have already lost most of their response. Their resonance persists until about 250 °C and disappears by 310 °C. This delayed optical evolution in the larger crystals is consistent with their higher transformation temperatures in diffraction and Raman spectroscopy and supports the size dependence of the transformation.

The CuSe samples show a different evolution. At room temperature, the resonance lies beyond the measured spectral window, and the absorbance rises monotonically towards 2000 nm because of intense intraband transitions.[26] This response remains largely unchanged up to 150 °C, decreases between 200 and 310 °C, and collapses between 310 and 340 °C. Substantial NIR absorbance persists well above 280 °C, by which temperature the klockmannite diffraction pattern has disappeared, and the cubic product has formed. The persistence of the plasmonic response beyond the structural transformation indicates that the carrier population continues to evolve after the parent phase has disappeared. Its subsequent disappearance is consistent with further chalcogen loss and the associated reduction in copper-vacancy concentration within the evolving copper-rich product. Thus, the optical measurements distinguish the formation of the cubic framework from the subsequent compositional evolution, indicating that the structural transformation does not mark the end of the electronic changes.

## ***Discussion***

The transformation of covellite CuS and klockmannite CuSe into cubic $Cu_{2-x}E$ ($E$ = S, Se) involves both the rearrangement of the chalcogen layer stacking and the compositional change. In both parent phases, the close-packed chalcogen layers stack as ABAACA. The adjacent A layers sit directly on top of each other, because covalent $(E_2)^{2-}$ dimers bond them together,[47,48] with S–S and Se–Se distances of 2.07 and 2.37 Å, respectively.[14,15] Approximately two-thirds of the chalcogen atoms belong to these dimers.[47] This sequence changes to ABCABC in the cubic product, while the orientation of the chalcogen layers is preserved. The basal plane of the parent structure consequently becomes a {111} plane of the face-centered cubic (fcc) product (Figure 6a, b), and the volume per chalcogen atom increases from 33.9 to 43.2 $Å^3$ in CuS and from 38.6 to 47.3 $Å^3$ in CuSe (Table S1). The transformation is therefore compositional rather than displacive, as the chalcogen layers keep their orientation, but the composition changes with chalcogen leaving the crystal.[45,49]

This structural relationship is supported by temperature-resolved diffraction. The surviving parent reflections satisfy $N = h^2 + hk + k^2$ divisible by three and form a $\sqrt{3} \times \sqrt{3}$ sublattice, which is the reciprocal net of the cubic product viewed along $\langle 111 \rangle$ (Figure 6c, d). The {110} reflection ($N = 3$) shifts to the cubic {220} position, whereas the {100}, {200} and {210} reflections ($N$ = 1, 4 and 7) disappear. These reflections are forbidden in ABC stacking and are therefore extinguished in the cubic product, while the ABAACA stacking of the parent phase allows them.[50,51] These selective extinctions distinguish the two structures despite their similar projected symmetry and establish the orientation relationship (001)hex ∥ {111}fcc.[36] Raman spectroscopy provides complementary evidence. In every sample, the S–S or Se–Se stretching mode survives the onset of the structural change and disappears during or at the end of the transformation.[43] The dimers therefore break as the transformation advances rather than before it.

Breaking the chalcogen dimers also drives the compositional change. Each atom in an $(E_2)^{2-}$ pair carries a formal charge of −1, compared with −2 for an isolated $E^{2-}$ ion.[11,52,53] Converting a dimer into two isolated anions therefore requires two additional electrons.[12,47] Under vacuum, without an external reducing agent, chalcogen removal as $E^0$ provides these electrons to the residual solid. One simple way to balance the charge is that the leaving atoms come from the dimers. When one atom of a dimer leaves as neutral $E^0$, its partner keeps both bonding electrons and becomes $E^{2-}$, so the dimer breaks without electrons from elsewhere. Since Cu is retained in the crystal, the Cu:$E$ ratio increases as the reaction proceeds:[45,54]

$$(2 - x)\ \mathrm{Cu}E \rightarrow \mathrm{Cu}_{2-x}E + (1 - x)\ E$$

The transformation thus couples dimer cleavage, chalcogen loss and restacking into a copper-rich phase (or in other words less copper-deficient). The same chalcogen pairs are involved in solution-phase transformations, where reducing agents supply the required electrons and copper-rich sulfides can form without sulfur leaving the crystal.[13,49] The two pathways therefore differ primarily in the source of the electrons and the fate of the chalcogen.

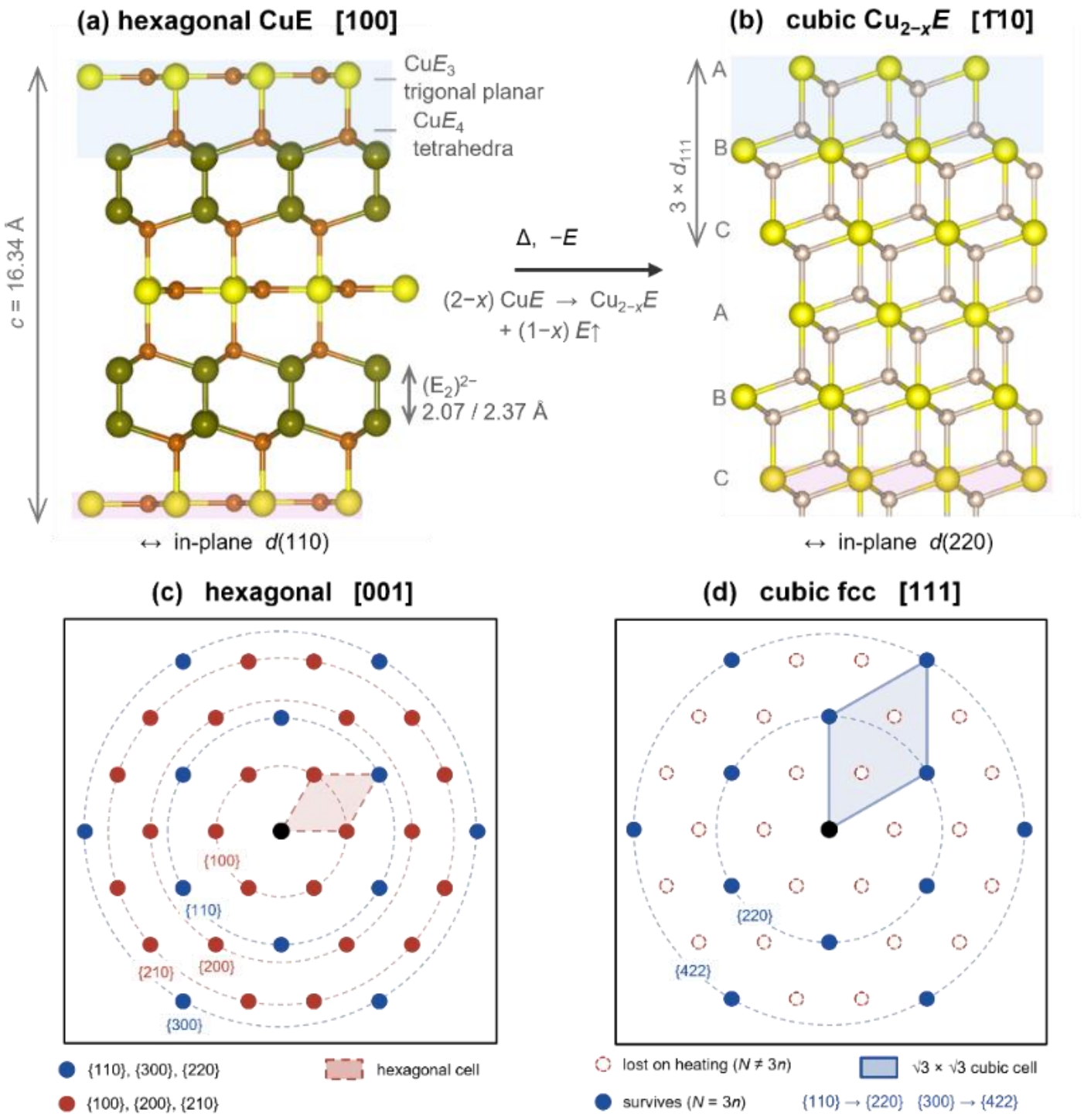

**Figure 6.** Structural relationship between parent and product phases. (a) Covellite CuS / klockmannite CuSe and (b) cubic $Cu_{2-x}E$. Both phases are viewed parallel to the chalcogen layers, along [100] hex and $[\bar{1}10]$ fcc. Yellow spheres are chalcogen atoms *E* and olive spheres are *E* atoms in $(E_2)^{2-}$ dimers. Small orange spheres are Cu, drawn pale in (b) because the Cu sites of the cubic phase are only partly occupied. Light blue bands mark the gap between two neighboring chalcogen layers, the interlayer spacing, and pink bands mark one chalcogen layer, within which the in-plane d-spacing is measured. (c, d) Reciprocal nets viewed along the stacking axis, as in the TEM. Reflections with $N = h^2 + hk + k^2$ divisible by three survive and form the net of the cubic product (blue). The others are extinguished (red).

Some of our measurements were made *in situ* where crystals were heated continuously in vacuum (TEM) or $N_2$ flow (XRD) and other complementary measurements were done *ex situ*, in air post heating. To connect the two sets of data, we also recorded XRD *ex situ* on aliquots heated in the same way (Figure S5). The *ex situ* XRD shows the same sequence as the *in situ* XRD, from covellite or klockmannite to the cubic product. The *ex situ* Raman and UV–Vis–NIR data can therefore be compared with the *in situ* results. For the NSs, the Raman temperatures agree with the *in situ* XRD within the 40 °C steps of the Raman series. The NPLs lose the dimer mode at 240 °C, about 60 °C before covellite disappears in the *in situ* XRD, so heating in air may speed up sulfur loss from these small crystals. The two *ex situ* methods also probe different aspects. Raman follows the dimers, and UV–Vis–NIR follows the quasi-free charge carriers (holes) concentration. In CuSe, the Se–Se mode disappears between 280 and 320 °C, but the NIR absorbance collapses only at 310–340 °C, so the holes outlast the dimers. In the TEM, a single crystal transforms within 6–25 °C range, inside the 40–140 °C window of the ensemble in XRD. The onset thus seems to vary from crystal to crystal.

The onset of the transformation depends strongly on lateral size. Chalcogen can escape and the product can nucleate at accessible surfaces, making both the fraction of edge sites and the distance to an edge important. Accordingly, ~50 nm CuS NPLs begin to transform at 160 °C, whereas the NSs begin at ≈200 °C. These samples share the same composition, structure, ligand shell and synthetic origin, so the 40 °C difference supports a genuine size dependence.[4,5] Raman spectroscopy separates the same two samples by 60 °C. Both onsets lie below the range reported for bulk covellite, which starts to decompose at about 300 °C,[45] by a margin consistent with the size dependence measured for other copper chalcogenide nanocrystals[30,31] and with solid-state transformations in general.[29] Nevertheless, both reach the same cubic phase, with cell parameters of 5.64 and 5.65 Å, and lose the dimer mode at the corresponding stage of the transformation. Size therefore influences when the transformation begins, rather than determining the final structure.

Specific chalcogens affect the transformation differently. Although the Se–Se bond is weaker than the S–S bond (266 kJ $mol^{-1}$ in elemental sulfur and 172 kJ $mol^{-1}$ in elemental selenium),[16] klockmannite starts to convert 40 °C later than covellite of the same lateral size. Breaking the dimer does not set the onset temperature. The onset is more likely the removal of the released chalcogen from the crystal, consistent with the lower volatility of selenium (boiling point 685 °C, against 445 °C for sulfur).[55] The structural mismatch at the parent–product interface may also the temperature range over which the transformation spreads through the crystal. The distance between neighboring chalcogen atoms within the basal plane increases from 3.79 to 3.94 Å for CuS and from 3.94 to 4.06 Å for CuSe, mismatches of 3.8% and 3.0% (Table S1). The jumps measured in the TEM, 3.4% and 2.0%, follow the same order. Consistent with the larger mismatch, CuS needs wider temperature range than CuSe to complete the transformation. These results suggest that chalcogen removal and interfacial strain contribute differently to the onset and propagation of the transformation.

The formation of the cubic phase does not, however, mark the end of compositional evolution. The cubic product continues to expand after the parent phase has disappeared, in all three crystals measured by TEM and in the ensemble diffraction. In the nanoplatelets, the parent structure expands at $3.4 \times 10^{-5}$ $K^{-1}$, a normal thermal rate,[56] whereas the product expands ten times faster, at $3.6 \times 10^{-4}$ $K^{-1}$ (Figure S7). In the CuSe NS, the fast expansion stops at about 300 °C, although the temperature keeps rising. In XRD, the product (220) reflection of the NPLs shifts by 1.3% between 240 and 400 °C, more than twice what the thermal expansion of the parent phase would give. Thermal expansion alone would give a small and nearly constant rate. It cannot explain a rate ten times higher, nor one that stops while the temperature keeps rising. The cubic cell of $Cu_{2-x}E$ grows as its relative copper content rises,[8,41,42] so the excess expansion is attributed to chalcogen that keeps leaving the product after it has become cubic.[57]

We therefore infer that the transformation proceeds in two stages. First, the chalcogen dimers break and chalcogen leaves the crystal, which lets the layers restack while preserving their orientation. Particle size and chalcogen identity influence the onset through two factors, the surface from which chalcogen can leave and how easily the released chalcogen diffuses to that surface and escapes. Second, further chalcogen loss changes the composition and carrier population of the already cubic framework without changing its symmetry. This second stage occurs in all samples, although its extent differs between them.

## Conclusions

In this work, we establish a two-stage mechanism for the thermal transformation of 2D covellite CuS and klockmannite CuSe into cubic $Cu_{2-x}E$. *In situ* electron and X-ray diffraction, together with Raman spectroscopy, show that the covalent $(E_2)^{2-}$ dimers break during the transformation and that the close-packed chalcogen layers restack from ABAACA to ABCABC. The layer orientation is preserved, (001) hex ǁ {111} fcc, while 40–50% of the chalcogen leaves the crystal. This chalcogen loss provides the electrons for dimer cleavage and makes the product less copper-deficient.

The onset of the phase transformation depends strongly on size. In XRD, 50 nm CuS nanoplatelets begin to transform about 40 °C below µm-large nanosheets and form the same product. CuSe begins 40 °C later than CuS despite its weaker dimer bond, which suggests that chalcogen removal is sets the onset. Once started, CuSe completes the transformation within a narrower temperature range, consistent with its smaller interfacial mismatch. The process continues after the parent phase has disappeared. The cubic lattice expands faster than thermal expansion allows, and the carrier population changes without any change of crystal symmetry, which we attribute to further chalcogen loss.

These findings separate the structural transformation from the subsequent change in stoichiometry and help to define the processing and operating temperatures of copper chalcogenide nanostructures in plasmonic, photothermal and thermoelectric applications.

## Acknowledgements

U.P, T.K., C.K. and R.L. acknowledge DFG for funding of SFB 1477 “Light-Matter Interactions at Interfaces”, project number 441234705. Dr. R. Schwartz is acknowledged for the technical help during Raman measurements. DFG is acknowledged for funding the transmission electron microscopes Jeol JEMARM200F NeoARM (INST 264/161-1 FUGG) and Thermo Fisher Talos L120C (INST 264/188-1 FUGG).

# Experimental Section

## *Synthesis*

CuS nanoplatelets were prepared by hot injection under argon atmosphere using standard Schlenk-line technique, following our previously reported procedure.[4] 0.1 mmol CuI in oleylamine was degassed and 1 mmol of sulfur as a 0.5 M solution in oleylamine was injected at 120 °C. The reaction was held for 2 min and quenched with ice water trap immediately to room temperature, giving platelets of ~50 nm lateral size.

CuS nanosheets were obtained from the same platelets by seeded growth. The purified platelets were redispersed and used as seeds, and further copper and sulfur precursors (amount) were supplied at a slow, controlled rate at 140 °C for 1 h. Because the sheets are grown from the platelets themselves, the two CuS samples share precursor chemistry, ligand environment and crystal phase, and differ only in lateral dimension.

CuSe nanosheets were also prepared by hot injection under argon, following our previously reported procedure.[5] 4 mmol selenium was dissolved in a 1:3 mixture of oleylamine/1-octadecene, and degassed at 70 °C. Further, 0.2 mmol CuI in oleylamine was injected at 220 °C. The mixture was refluxed for 10 min and quenched to room temperature, producing NSs with 1–4 μm lateral size.

All products were purified by repeated precipitation with addition of acetone and isopropanol, and final products were stored in toluene until use.

## *TEM and in situ TEM heating measurements*

Room-temperature imaging and SAED were performed on a Thermo Fisher Talos-L120C instrument operated at 120 kV. Samples were prepared by drop-casting a dilute dispersion onto carbon-coated copper grids and evaporating the solvent.

*In situ* heating measurements were performed using a probe-corrected JEOL JEM-ARM200F NeoARM with a cold field emission gun operated at 200 kV with a heating holder. Dispersions were drop-cast directly onto the Protochips MEMS-based SiN chip and dried. Specimens were heated at 0.5 °C $s^{-1}$ from 25 to 400 °C while images were acquired continuously as a series. Each frame was Fourier transformed using a Python script, and the d-spacings of all reflections were extracted and tracked automatically (Supporting Information).

## *In situ XRD*

*In situ* XRD measurements were carried out in a Stoe Stadi P diffractometer, with Co Kα1 radiation. The specimen was mounted on a platinum sheet acting as a direct heater inside an MRI TC-basic oven, with Kapton foil covering the beam windows. After flushing with $N_2$ at 40 mL $min^{-1}$, the samples were heated in 20 °C steps at 5 °C $min^{-1}$ with 5 min equilibration at each step. Four scans were collected and averaged at each temperature (0.016° step, 25 s per step). After the final temperature of 400 °C, the samples were cooled to room temperature at 10 °C $min^{-1}$.

### ***Raman spectroscopy***

Raman measurements were performed *ex situ*. Separate aliquots of each sample were drop-cast onto Si substrates, heated in air on a heating mantle for 3 min at the target temperature, cooled to room temperature and then measured. Each spectrum therefore comes from an independent specimen and reports the structure retained after thermal treatment. Spectra were recorded in a self-built micro-Raman system using 532 nm laser excitation. The laser was focused to a spot size of about 1 µm on the sample surface with a 100x microscope objective, and the inelastically scattered light was collected in backscattering geometry. The backscattered light was analyzed using a grating spectrometer and a Peltier-cooled charge-coupled device (CCD). Treatment temperatures were 40–320 °C at 40 °C intervals. For comparison, XRD patterns were also recorded *ex situ* on aliquots heated in air for 5 min (Figure S5).

### ***UV–vis–NIR spectroscopy***

Optical absorption spectra were recorded *ex situ* following the same protocol as the Raman measurements. Separate aliquots on glass substrates were heated to the target temperature for 3 min, cooled to room temperature and measured over 300–2500 nm on a Perkin-Elmer instrument.

## References

(1) Chen, L.; Hu, H.; Chen, Y.; Gao, J.; Li, G. Plasmonic Cu 2−x S nanoparticles: a brief introduction of optical properties and applications. *Mater. Adv.* **2021**, *2*, 907–926.

(2) Bekenstein, Y.; Vinokurov, K.; Keren-Zur, S.; Hadar, I.; Schilt, Y.; Raviv, U.; Millo, O.; Banin, U. Thermal doping by vacancy formation in copper sulfide nanocrystal arrays. *Nano letters* **2014**, *14*, 1349–1353.

(3) Riha, S. C.; Johnson, D. C.; Prieto, A. L. Cu2Se nanoparticles with tunable electronic properties due to a controlled solid-state phase transition driven by copper oxidation and cationic conduction. *Journal of the American Chemical Society* **2011**, *133*, 1383–1390.

(4) Lesyuk, R.; Klein, E.; Yaremchuk, I.; Klinke, C. Copper sulfide nanosheets with shape-tunable plasmonic properties in the NIR region. *Nanoscale* **2018**, *10*, 20640–20651.

(5) Parekh, U.; Didukh, N.; Dabelstein, S.; Piehler, R.; Klein, E.; Kaushal, J.; Korn, T.; Lochbrunner, S.; Klinke, C.; Scheel, S.*; et al.* Unlocking Klockmannite: Formation of Colloidal Quasi-2D CuSe Nanocrystals and Photo-Physical Properties Arising From Crystal Anisotropy. *Small (Weinheim an der Bergstrasse, Germany)* **2026**, *22*, e12836.

(6) Zhang, Y.; Xing, C.; Liu, Y.; Spadaro, M. C.; Wang, X.; Li, M.; Xiao, K.; Zhang, T.; Guardia, P.; Lim, K. H.*; et al.* Doping-mediated stabilization of copper vacancies to promote thermoelectric properties of Cu2−xS. *Nano Energy* **2021**, *85*, 105991.

(7) Liu, H.; Shi, X.; Xu, F.; Zhang, L.; Zhang, W.; Chen, L.; Li, Q.; Uher, C.; Day, T.; Snyder, G. J. Copper ion liquid-like thermoelectrics. *Nature materials* **2012**, *11*, 422–425.

(8) Coughlan, C.; Ibáñez, M.; Dobrozhan, O.; Singh, A.; Cabot, A.; Ryan, K. M. Compound Copper Chalcogenide Nanocrystals. *Chemical reviews* **2017**, *117*, 5865–6109.

(9) Mikuła, A.; Mars, K.; Nieroda, P.; Rutkowski, P. Copper Chalcogenide-Copper Tetrahedrite Composites-A New Concept for Stable Thermoelectric Materials Based on the Chalcogenide System. *Materials (Basel, Switzerland)* **2021**, *14*.

(10) Tappan, B. A.; Brutchey, R. L. Polymorphic Metastability in Colloidal Semiconductor Nanocrystals. *ChemNanoMat* **2020**, *6*, 1567–1588.

(11) Quintana-Ramirez, P. V.; Arenas-Arrocena, M. C.; Santos-Cruz, J.; Vega-González, M.; Martínez-Alvarez, O.; Castaño-Meneses, V. M.; Acosta-Torres, L. S.; La Fuente-Hernández, J. de. Growth evolution and phase transition from chalcocite to digenite in nanocrystalline copper sulfide: Morphological, optical and electrical properties. *Beilstein journal of nanotechnology* **2014**, *5*, 1542–1552.

(12) Morales-García, A.; Soares, A. L.; Dos Santos, E. C.; Abreu, H. A. de; Duarte, H. A. First-principles calculations and electron density topological analysis of covellite (CuS). *The journal of physical chemistry. A* **2014**, *118*, 5823–5831.

(13) Liu, Y.; Liu, M.; Swihart, M. T. Reversible Crystal Phase Interconversion between Covellite CuS and High Chalcocite Cu 2 S Nanocrystals. *Chem. Mater.* **2017**, *29*, 4783–4791.

(14) L.G. Berry. The crystal structure of covellite, cuse and klockmannite, cuse. *American Mineralogist* **1954**, *39*, 504–509.

(15) OHMASA, M.; SUZUKI, M.; TAKÉUCHI, Y. A refinement of the crystal structure of covellite, CuS. *Mineralogical Journal* **1977**, *8*, 311–319.

(16) Kaur, D.; Sharma, P.; Bharatam, P. V. A comparative study on the nature and strength of O–O, S–S, and Se–Se bond. *Journal of Molecular Structure: THEOCHEM* **2007**, *810*, 31–37.

(17) Sands, T. D.; Washburn, J.; Gronsky, R. High Resolution Observations of Copper Vacancy Ordering in Chalcocite (Cu2S) and the Transformation to Djurleite (Cu1.97 to 1.94S). *phys. stat. sol. (a)* **1982**, *72*, 551–559.

(18) Zhang, Y.; Yang, X.; Wu, J.; He, S.; Fan, R.; Yan, S.; Wu, J.; Wei, Q.; Chen, L. Chemically Driven Crystal Phase Selective Transformation of Covellite CuS Nanocrystals. *Chem. Mater.* **2024**, *36*, 9584–9593.

(19) He, S.; Wu, J.; Zhang, X.; Zhou, Y.; Chen, S.; Chen, L. Sulfur Precursor Conversion Pathways in Phase Control of Cu2-xS Nanocrystals. *Inorganic chemistry* **2025**, *64*, 23961–23969.

(20) Luther, J. M.; Jain, P. K.; Ewers, T.; Alivisatos, A. P. Localized surface plasmon resonances arising from free carriers in doped quantum dots. *Nature materials* **2011**, *10*, 361–366.

(21) Poddubny, A.; Iorsh, I.; Belov, P.; Kivshar, Y. Hyperbolic metamaterials. *Nature Photon* **2013**, *7*, 948–957.

(22) Narimanov, E. E.; Kildishev, A. V. Naturally hyperbolic. *Nature Photon* **2015**, *9*, 214–216.

(23) Caldwell, J. D.; Kretinin, A. V.; Chen, Y.; Giannini, V.; Fogler, M. M.; Francescato, Y.; Ellis, C. T.; Tischler, J. G.; Woods, C. R.; Giles, A. J.*; et al.* Sub-diffractional volume-confined polaritons in the natural hyperbolic material hexagonal boron nitride. *Nature communications* **2014**, *5*, 5221.

(24) Venturi, G.; Mancini, A.; Melchioni, N.; Chiodini, S.; Ambrosio, A. Visible-frequency hyperbolic plasmon polaritons in a natural van der Waals crystal. *Nature communications* **2024**, *15*, 9727.

(25) Córdova-Castro, R. M.; Casavola, M.; van Schilfgaarde, M.; Krasavin, A. V.; Green, M. A.; Richards, D.; Zayats, A. V. Anisotropic Plasmonic CuS Nanocrystals as a Natural Electronic Material with Hyperbolic Optical Dispersion. *ACS nano* **2019**, *13*, 6550–6560.

(26) Parekh, U.; Tiwari, A.; Gompf, B.; Didukh, N.; Kaushal, J.; Scheel, S.; Klinke, C.; Lesyuk, R. Natural Hyperbolic Dispersion in Anisotropic Bulk and Nanoscaled Copper Chalcogenides. *Nano letters* [Online early access]. DOI: 10.1021/acs.nanolett.6c02585. Published Online: Oct. 12, 2026.

(27) Buffat, P.; Borel, J.-P. Size effect on the melting temperature of gold particles. *Phys. Rev. A* **1976**, *13*, 2287–2298.

(28) Vollath, D.; Fischer, F. D.; Holec, D. Surface energy of nanoparticles - influence of particle size and structure. *Beilstein journal of nanotechnology* **2018**, *9*, 2265–2276.

(29) Wilde, G. Structural Phase Transformations in Nanoscale Systems. *Adv Eng Mater* **2021**, *23*.

(30) Hu, M.; Liu, J.; Guo, W.; Liu, X.; Rignanese, G.-M.; Yang, T. Size-Dependent Thermodynamic Stability of Copper Sulfide Nanoparticles. *Chem. Mater.* **2024**, *36*, 7108–7116.

(31) Rivest, J. B.; Fong, L.-K.; Jain, P. K.; Toney, M. F.; Alivisatos, A. P. Size Dependence of a Temperature-Induced Solid–Solid Phase Transition in Copper(I) Sulfide. *J. Phys. Chem. Lett.* **2011**, *2*, 2402–2406.

(32) Wu, X.-J.; Huang, X.; Liu, J.; Li, H.; Yang, J.; Li, B.; Huang, W.; Zhang, H. Two-dimensional CuSe nanosheets with microscale lateral size: synthesis and template-assisted phase transformation. *Angewandte Chemie (International ed. in English)* **2014**, *53*, 5083–5087.

(33) Hole, B.; Luo, Q.; Garcia, R.; Xie, W.; Rudman, E.; Nguyen, C. L. T.; Dhakal, D.; Young, H. L.; Thompson, K. L.; Butterfield, A. G.*; et al.* Temperature-Dependent Selection of Reaction Pathways, Reactive Species, and Products during Postsynthetic Selenization of Copper Sulfide Nanoparticles. *Chem. Mater.* **2023**, *35*, 9073–9085.

(34) Sabah, F. A.; Ahmed, N. M.; Hassan, Z.; Rasheed, H. S. Effect of Annealing on the Electrical Properties of CuxS Thin Films. *Procedia Chemistry* **2016**, *19*, 15–20.

(35) Santos Cruz, J.; Mayén Hernández, S. A.; Paraguay Delgado, F.; Zelaya Angel, O.; Castanedo Pérez, R.; Torres Delgado, G. Optical and Electrical Properties of Thin Films of CuS Nanodisks Ensembles Annealed in a Vacuum and Their Photocatalytic Activity. *International Journal of Photoenergy* **2013**, *2013*, 1–9.

(36) McDowell, M. T.; Lu, Z.; Koski, K. J.; Yu, J. H.; Zheng, G.; Cui, Y. In situ observation of divergent phase transformations in individual sulfide nanocrystals. *Nano letters* **2015**, *15*, 1264–1271.

(37) Koren, B.; Friedman, O.; Maman, N.; Hayun, S.; Ezersky, V.; Golan, Y. Sample preparation induced phase transitions in solution deposited copper selenide thin films. *RSC advances* **2021**, *12*, 277–284.

(38) Yu, L.; Hudak, B. M.; Ullah, A.; Thomas, M. P.; Porter, C. C.; Thisera, A.; Pham, R. H.; Alwis Goonatilleke, M. de; Guiton, B. S. Unveiling the Microscopic Origins of Phase Transformations: An in Situ TEM Perspective. *Chem. Mater.* **2020**, *32*, 639–650.

(39) He, F.-G.; Oldenburg, K.; Lesyuk, R.; Klinke, C. Decoding Thermal Stability: In Situ Insights into Phase Controlled Phosphine-Free Colloidal Bi-Te Nanosheets. *ACS nano* **2026**, *20*, 20857–20868.

(40) Williams, D. B.; Carter, C. B. *Transmission Electron Microscopy*; Springer US: Boston, MA, 2009.

(41) Will, G.; Hinze, E.; Abdelrahman, A. R. M. Crystal structure analysis and refinement of digenite, Cu1.8S, in the temperature range 20 to 500 C under controlled sulfur partial pressure. *ejm* **2002**, *14*, 591–598.

(42) Chakrabarti, D. J.; Laughlin, D. E. The Cu−Se (Copper-Selenium) system. *Bulletin of Alloy Phase Diagrams* **1981**, *2*, 305–315.

(43) Ishii, M.; Shibata, K.; Nozaki, H. Anion Distributions and Phase Transitions in CuS1-xSex(x = 0-1) Studied by Raman Spectroscopy. *Journal of Solid State Chemistry* **1993**, *105*, 504–511.

(44) Samanta, S.; Gusain, M.; Zhang, Y.; Zhan, Y.; Zhang, H.; Wang, L.; Xiong, S. Deep Dive into Lattice Dynamics and Phonon Anharmonicity for Intrinsically Low Thermal Expansion Coefficient in CuS. *ChemNanoMat* **2022**, *8*.

(45) Sarapajevaite, G.; Baltakys, K. Thermal stability and decomposition mechanism of synthetic covellite samples. *J Therm Anal Calorim* **2022**, *147*, 10951–10963.

(46) Jain, P. K.; Manthiram, K.; Engel, J. H.; White, S. L.; Faucheaux, J. A.; Alivisatos, A. P. Doped nanocrystals as plasmonic probes of redox chemistry. *Angewandte Chemie (International ed. in English)* **2013**, *52*, 13671–13675.

(47) Conejeros, S.; Moreira, I. d. P. R.; Alemany, P.; Canadell, E. Nature of holes, oxidation states, and hypervalency in covellite (CuS). *Inorganic chemistry* **2014**, *53*, 12402–12406.

(48) Milman, V. Klockmannite, CuSe: structure, properties and phase stability from ab initio modeling. *Acta crystallographica. Section B, Structural science* **2002**, *58*, 437–447.

(49) Xie, Y.; Bertoni, G.; Riedinger, A.; Sathya, A.; Prato, M.; Marras, S.; Tu, R.; Pellegrino, T.; Manna, L. Nanoscale Transformations in Covellite (CuS) Nanocrystals in the Presence of Divalent Metal Cations in a Mild Reducing Environment. *Chemistry of materials : a publication of the American Chemical Society* **2015**, *27*, 7531–7537.

(50) Kirkland, A. I.; Jefferson, D. A.; Duff, D. G.; Edwards, P. P.; Gameson, I.; Johnson, B. F. G.; Smith, D. J. Structural studies of trigonal lamellar particles of gold and silver. *Proceedings of the Royal Society of London. Series A: Mathematical and Physical Sciences* **1993**, *440*, 589–609.

(51) Tan, T.; Zhang, S.; Wang, J.; Zheng, Y.; Lai, H.; Liu, J.; Qin, F.; Wang, C. Resolving the stacking fault structure of silver nanoplates. *Nanoscale* **2021**, *13*, 195–205.

(52) Goh, S. W.; Buckley, A. N.; Lamb, R. N. Copper(II) sulfide? *Minerals Engineering* **2006**, *19*, 204–208.

(53) Folmer, J.; Jellinek, F. The valence of copper in sulphides and selenides: An X-ray photoelectron spectroscopy study. *Journal of the Less Common Metals* **1980**, *76*, 153–162.

(54) Waldner, P. Solid-State Phase Equilibria of the Cu-S System: Thermodynamic Modeling. *J. Phase Equilib. Diffus.* **2018**, *39*, 810–819.

(55) David R. Lide. *CRC Handbook of Chemistry and Physics, 84th Edition*; CRC Press, 2003.

(56) Selivanov, E. N.; Gulyaeva, R. I.; Vershinin, A. D. Thermal expansion and phase transformations of copper sulfides. *Inorg Mater* **2007**, *43*, 573–578.

(57) Dennyson Savariraj, A.; Kim, H.-J.; Karuppanan, S.; Prabakar, K. Phase Transformation and Evolution of Localized Surface Plasmon Resonance in Cu 2– x S Thin Films Deposited at 60 °C. *J. Phys. Chem. C* **2017**, *121*, 25440–25446.

# Supporting Information

# Probing phase robustness and size effect in 2D nanosized copper chalcogenides via *in situ* tracking

Urvi Parekh[1], Liubomyr Matviishyn[1], Henrik Lund[2], Kevin Oldenburg[3], Tobias Korn[1], Christian Klinke[1,3], Rostyslav Lesyuk[1,4,*]

[1] Institute of Physics, University of Rostock, Albert-Einstein-Straße 23, 18059 Rostock, Germany

[2] Leibniz-Institut für Katalyse e.V. an der Universität Rostock, Albert-Einstein-Straße 29a, 18059 Rostock, Germany

[3] Department “Life, Light & Matter”, University of Rostock, Albert-Einstein-Straße 25, 18059 Rostock, Germany

[4] Pidstryhach Institute for applied problems of mechanics and mathematics of NAS of Ukraine, Naukowa str. 3b, 79060 Lviv, Ukraine

*corresponding author: rostyslav.lesyuk@uni-rostock.de

| Phase | Formula | Space group | $a$ (Å) | $c$ (Å) | Volume per chalcogen ($Å^3$) | In-plane d-spacing (Å) | Interlayer spacing (Å) |
| --- | --- | --- | --- | --- | --- | --- | --- |
| Covellite | $CuS$ | $P6_3/mmc$ | 3.7938 | 16.341 | 33.9 | 1.897 | 2.72 |
| Klockmannite | $CuSe$ | $P6_3/mmc$ | 3.938 | 17.25 | 38.6 | 1.969 | 2.88 |
| High digenite | $Cu_{1.8}S$ | $Fm\bar{3}m$ | 5.57 | – | 43.2 | 1.969 | 3.22 |
| Berzelianite | $Cu_{2-x}Se$ | $Fm\bar{3}m$ | 5.739 | – | 47.3 | 2.029 | 3.31 |

**Table S1.** Cells of the parent and product phases. The volume per chalcogen atom is the cell volume divided by the number of S or Se atoms in the cell, which is 6 in the hexagonal cells and 4 in the cubic cells. The in-plane spacing is $d(110)$ in the hexagonal cells and $d(220)$ in the cubic cells. The interlayer spacing is the mean distance between neighboring S or Se layers, $d(006)$ in hexagonal cells and $d(111)$ in cubic cells.

## FFT processing method

Single crystals were heated from 25 to 400 °C while images were recorded continuously. Each frame was assigned a temperature from its time stamp in milliseconds. Each frame was read from its DM4 file together with the pixel calibration stored in the file, and the pixel size was converted to nanometers. A square region within the sample was selected from the center of the 4096 × 4096 pixel image and Fourier transformed. A Gaussian-blurred copy of the FFT served as background and was subtracted. The result was multiplied by an intensity factor, which raises faint reflections above the fixed intensity cut-off and values below this cut-off threshold were set to zero. The bright central spot of the FFT was masked so that the spots can be detected easily.

Reflections were then located with a Laplacian-of-Gaussian detector, which detects bright, roughly circular spots of 5–15 pixels above an intensity threshold. The spots were tracked through the series by their position. A spot that appeared within 4 pixels of a spot in the previous frames kept the same label, and any other spot at new position received a new one. For every frame, the script saved the FFT with the labeled spots and a scale bar (Figure S1), together with a table of each spot’s distance from the center ($1/d$) against time.

After the transformation, the NPL gives a rectangular pattern instead of a six-fold one (Figure S2c). This is not a new phase. It is the same cubic product viewed along $\langle 112 \rangle$ instead of $\langle 111 \rangle$ (Figure S7). The two directions are 19.5° apart and share the $\{220\}$ reflection. It is most likely because of the tilt of the platelet, which changes the pattern. In the $\langle 112 \rangle$ pattern, the cubic $\{111\}$ and $\{311\}$ reflections lie close to the parent $\{100\}$ and $\{200\}$ reflections. The tracking keeps the parent labels for these spots, so their lines in Figure S3a continue or jump instead of ending. The $\{311\}$ reflection gives the same cubic lattice parameter as the $\{220\}$.

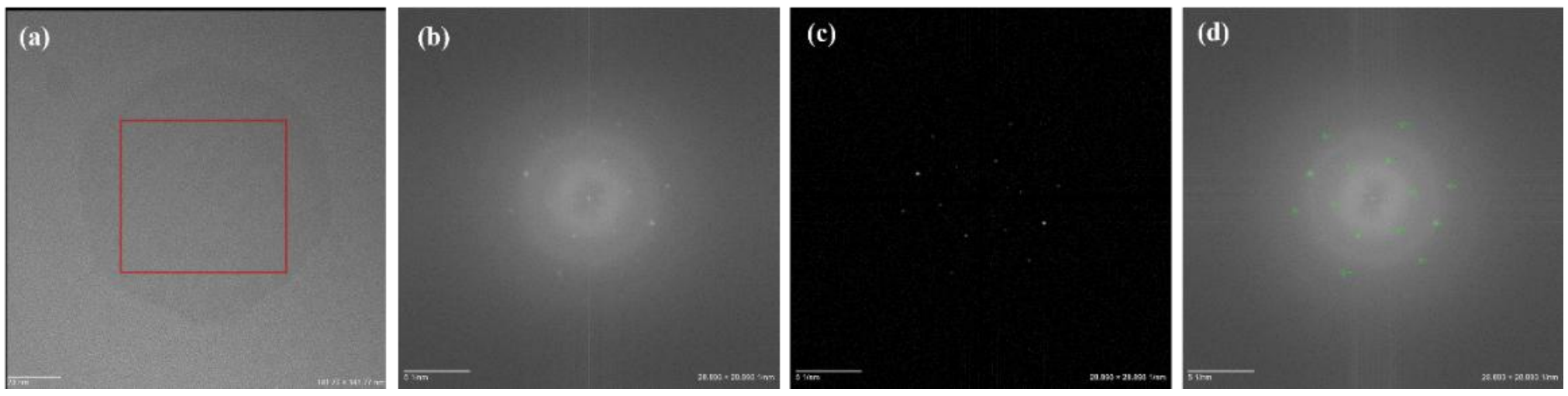

**Figure S1.** Analysis of one frame of the in situ TEM series, shown for the CuS NPL. (a) TEM image with the square region used for the Fourier transform marked. (b) FFT of this region. (c) The same FFT after background subtraction, amplification, thresholding and masking of the central spot. (d) Detected reflections marked by numbered green circles.

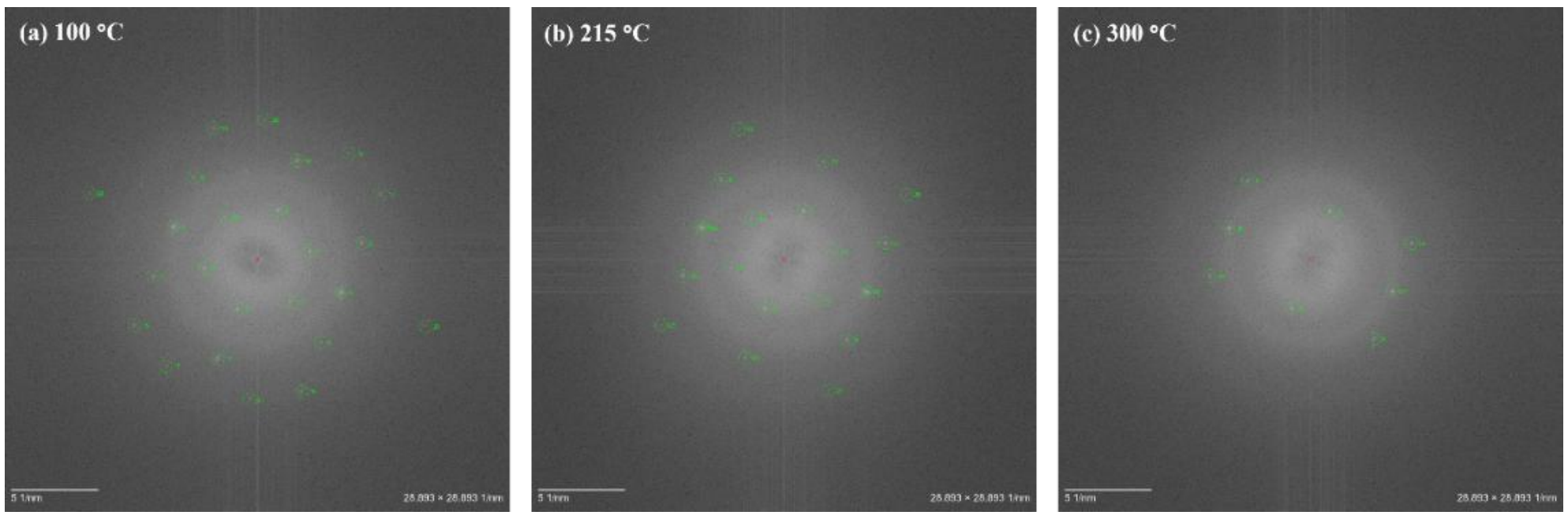

**Figure S2.** Selected frames of FFT series of CuS NPL during heating, with the temperature given in each panel. The parent (110) reflection (spot 0) splits into two spots when the (220) reflection of the cubic product appears next to it (spot 36). Both coexist between 215 and 223 °C, after which only the cubic reflection remains.

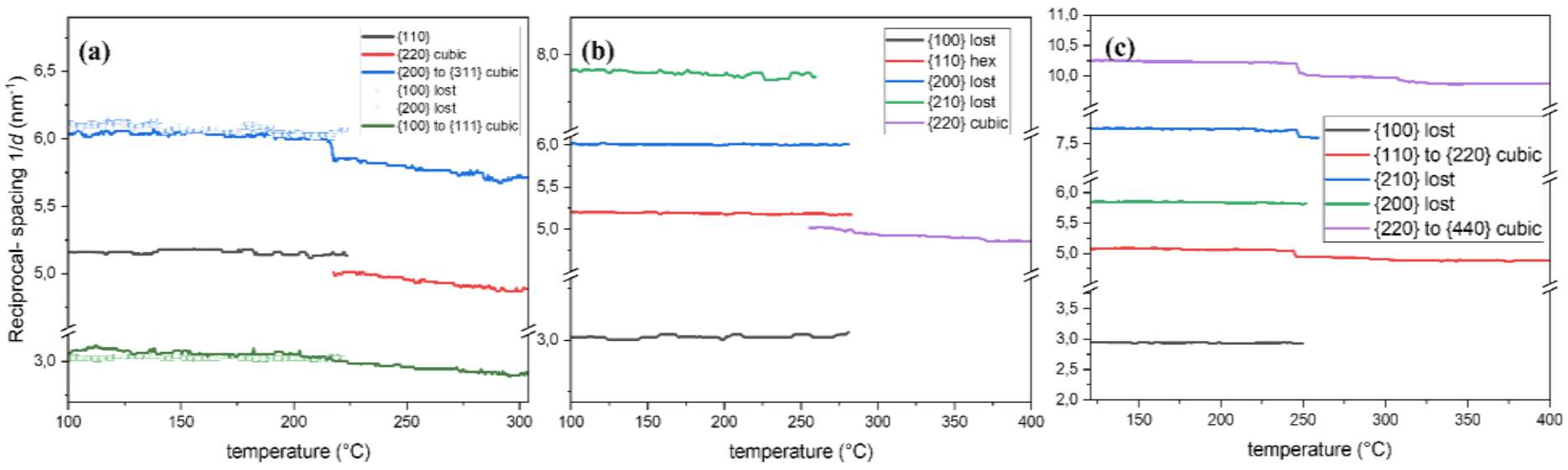

**Figure S3.** Reciprocal spacing 1/$d$ of the tracked reflections versus temperature for (a) the CuS NPL, (b) the CuS NS and (c) the CuSe NS. In (a) NPL solid lines show reflections that continue into the cubic product, and open squares show reflections that are lost. In the NPL (a), some {100} and {200} reflections disappear at about 223 °C, together with the parent {110}. The other {100} and {200} lines continue as the cubic {111} and {311}, and the {110} line continues as the cubic {220}. All three cubic reflections belong to the ⟨112⟩ zone, on which the platelet ends, probably after a tilt

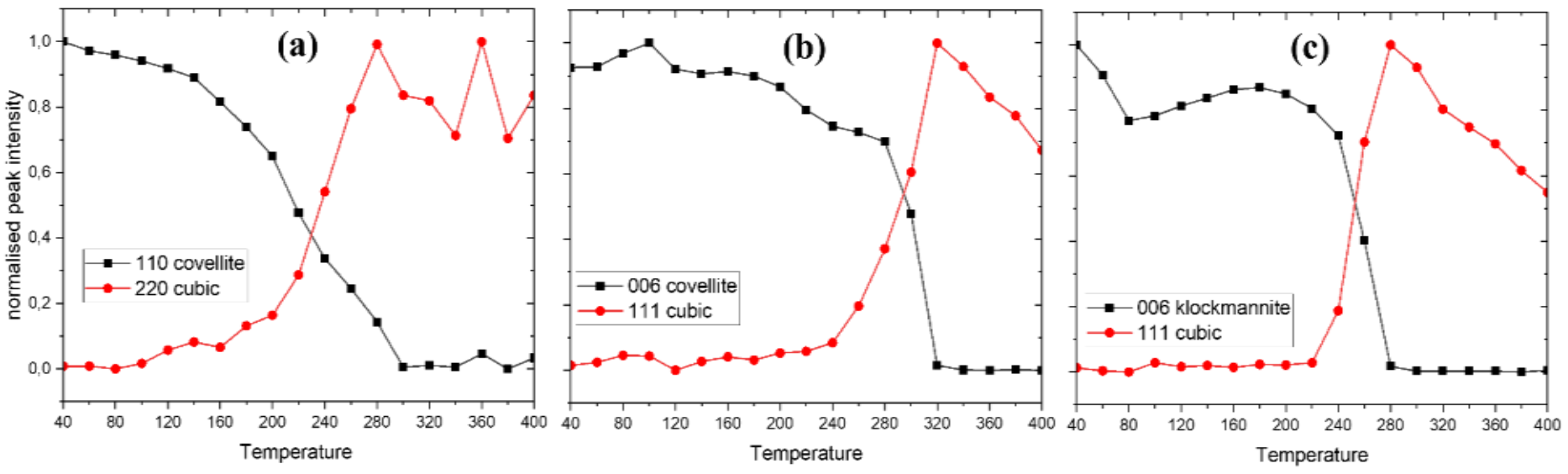

**Figure S4.** Integrated intensities of selected reflections versus temperature from in situ XRD (Co Kα1) of (a) CuS NPLs, (b) CuS NSs and (c) CuSe NSs. Each curve is normalized to its maximum.

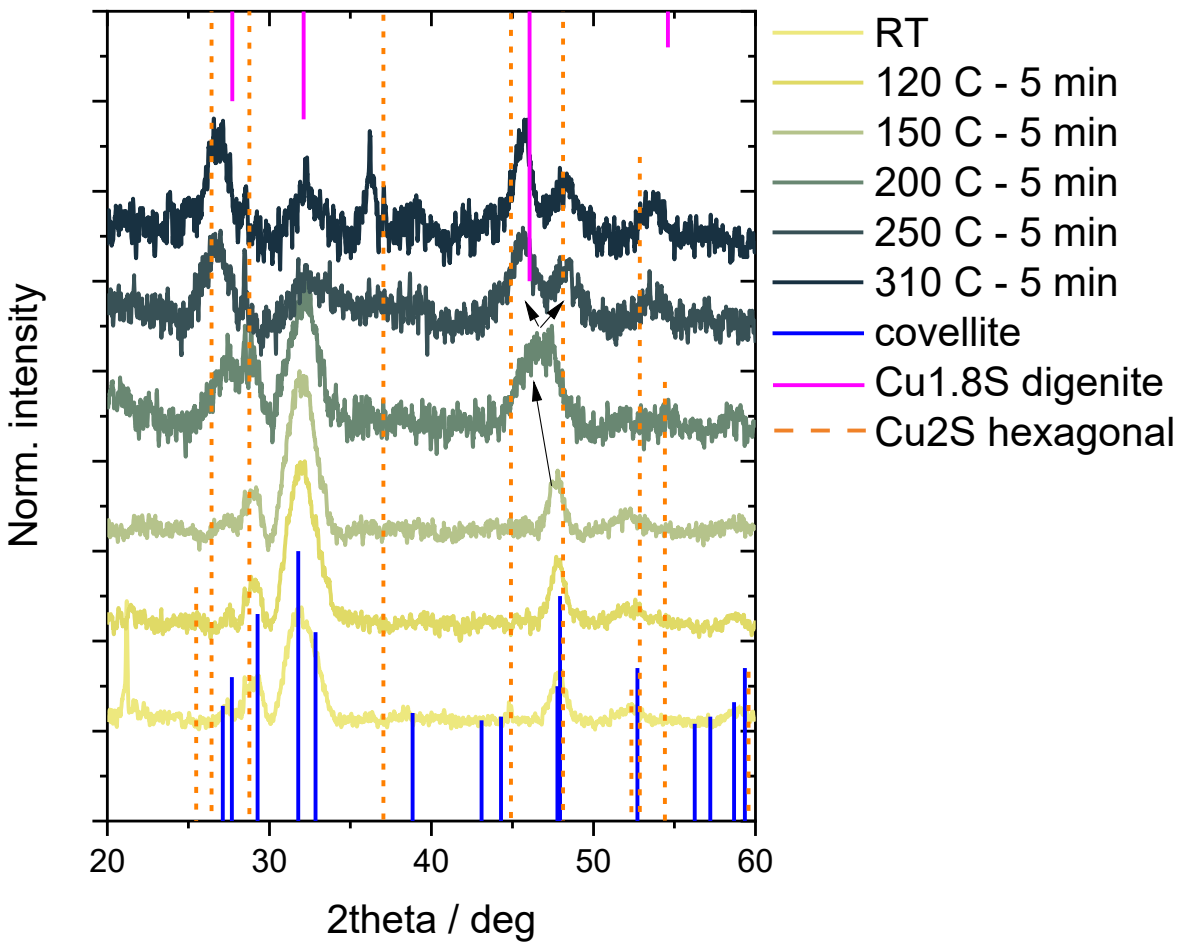

**Figure S5.** XRD spectra after heating in air at increasing temperatures (ex situ), confirming the phase transformation in air.

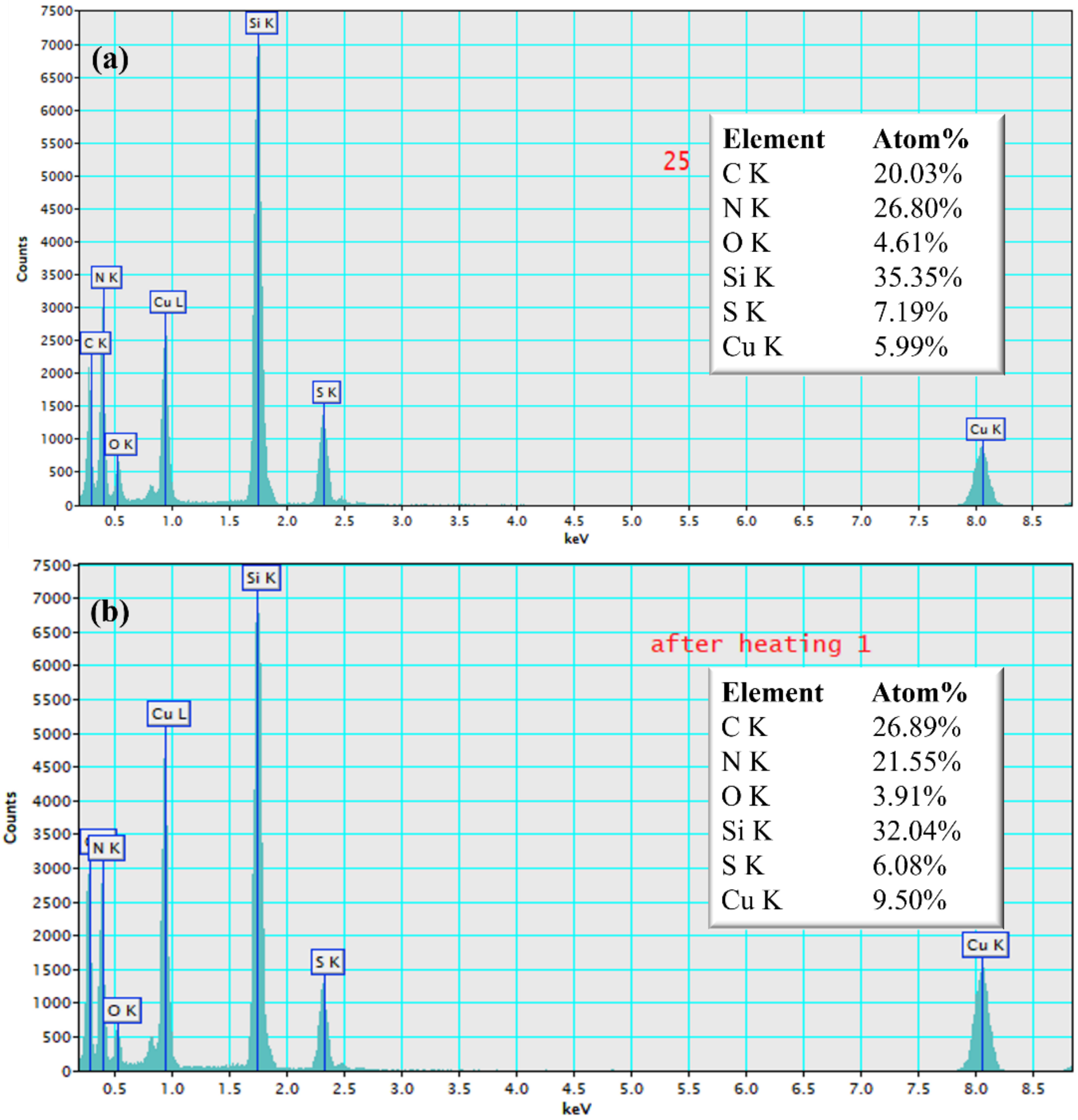

| Element | Atom% |
| --- | --- |
| C K | 20.03% |
| N K | 26.80% |
| O K | 4.61% |
| Si K | 35.35% |
| S K | 7.19% |
| Cu K | 5.99% |

| Element | Atom% |
| --- | --- |
| C K | 26.89% |
| N K | 21.55% |
| O K | 3.91% |
| Si K | 32.04% |
| S K | 6.08% |
| Cu K | 9.50% |

**Figure S6.** EDS spectra of CuS before (T=25 $^oC$) and after one cycle of heating and cooling down to room temperature, showing the rise of the Cu:S ratio.